\documentclass[sigconf,nonacm]{acmart}

\usepackage{pvldb}

\usepackage{graphicx}
\usepackage{microtype}
\usepackage{epstopdf}
\usepackage{flushend}
\usepackage{balance}
\usepackage{xcolor}
\usepackage{verbatim}
\usepackage{listings}
\usepackage{booktabs}
\usepackage{nicefrac}
\usepackage{paralist}
\usepackage{subcaption}
\usepackage[noend]{algpseudocode}

\usepackage{soul}
\usepackage{subfiles}
\usepackage{multirow}
\usepackage{enumitem}
\usepackage{tabularx}
\usepackage{xspace}
\usepackage{comment}

\usepackage[normalem]{ulem}

\definecolor{BrickRed}{rgb}{0.8, 0.25, 0.33}
\definecolor{comment-red}{rgb}{1,0,0}
\definecolor{OliveGreen}{rgb}{0,0.6,0}
\definecolor{Blue}{rgb}{0.01, 0.28, 0.8}
\definecolor{SeaGreen}{RGB}{46,139,87}

\usepackage{tikz}

\DeclareRobustCommand{\figstep}[1]{\tikz[baseline=(mark.base)]{\node[circle,fill=black,draw=none,inner sep=0pt,minimum size=7.5pt,text=white,font=\sffamily\mdseries\fontsize{6}{6}\selectfont] (mark) {#1};}}
\DeclareRobustCommand{\updatestep}[1]{\tikz[baseline=(mark.base)]{\node[rectangle,fill=black,draw=none,inner sep=0pt,minimum size=7.5pt,text=white,font=\sffamily\mdseries\fontsize{6}{6}\selectfont] (mark) {#1};}}

\definecolor{OliveGreen}{rgb}{0,0.6,0}
            
\usepackage{algorithm}
\usepackage{float}
\newfloat{algorithm}{t}{lop}

\newcommand{\name}{\texorpdfstring{Rewind\protect\nobreakdash-HNSW}{Rewind-HNSW}\xspace}
\AtBeginDocument{\emergencystretch=1em\lefthyphenmin=2\righthyphenmin=3}

\def\thepapertitle{\name: Memory-Efficient Rewindable HNSW}
\begin{document}
\title{\thepapertitle}

\definecolor{mygreen}{HTML}{03C03C}
\lstset {
language=Python,
mathescape,
basicstyle=\ttfamily\small,
keywordstyle=\ttfamily\bfseries\color{blue},
commentstyle=\color{mygreen},
numbers=left,
numberstyle=\small,
numbersep=5pt,
tabsize=1,
gobble=0,
stepnumber=1,
xleftmargin=15pt,
escapeinside={(@*}{*@)},
morekeywords={},
columns=fullflexible,
}

\setlist[itemize]{leftmargin=*}


\author{Victor Harry Shea}
\affiliation{\institution{University of Calgary}\country{}}
\email{victor.shea@ucalgary.ca}

\author{Qi Chen}
\affiliation{\institution{Microsoft Research}\country{}}
\email{cheqi@microsoft.com}

\author{Baotong Lu}
\affiliation{\institution{Microsoft Research}\country{}}
\email{baotonglu@microsoft.com}

\author{Qianxi Zhang}
\affiliation{\institution{Microsoft Research}\country{}}
\email{qianxi.zhang@microsoft.com}

\author{Tianzheng Wang}
\affiliation{\institution{Simon Fraser University}\country{}}
\email{tzwang@sfu.ca}

\author{Kaisong Huang}
\authornote{Corresponding author.}
\affiliation{\institution{University of Calgary}\country{}}
\email{kaisong.huang@ucalgary.ca}

\begin{abstract}
Hierarchical navigable small world (HNSW) indexes are widely used for in-memory approximate nearest neighbor search. 
Increasingly, many applications also require support for querying earlier states of an evolving vector collection, such as 
agent memory services whose revisions need to be inspected or rolled back.
However, providing such versioning support in HNSW is non-trivial: 
search follows graph topology which is rewired by vector inserts and replacements, so searching for an earlier version requires that version's topology, not only visible vectors.
Existing approaches often keep a full index per version or per update, which bloat memory usage and add non-trivial performance overhead.  

We present \name, a memory-efficient, multi-version HNSW index that retains high query performance. 
The key idea is to version the graph at the granularity of individual adjacency lists. 
\name stores each vector and its latest adjacency list only once, and rolls back to older versions on demand using \textit{reverse deltas} that store older adjacency lists as differences from newer ones. 
Each historical query traverses exactly the graph of its target version.
\name uses on average 86.9\% less memory than prior approaches on various datasets, while retaining high performance for querying the latest index version. 
\end{abstract}

\maketitle


\pagestyle{plain}
\thispagestyle{plain}

\section{Introduction}
\label{sec:intro}
Hierarchical navigable small world (HNSW)~\cite{HNSW} indexes have been widely used to accelerate in-memory approximate nearest neighbor queries. 
The main idea is to greedily route through a hierarchy of proximity graphs, with higher levels being more sparse to accelerate search.
Like other graph-based structures, connections in HNSW are implemented using adjacency lists, which define the routes available to search. 
The answer to a query thus depends not only on which vectors are stored, but also on graph topology, which in turn continuously evolves, usually in batches~\cite{OracleAIVectorSearchGuide,OracleHNSWTransactionPersistence}. 

\subsection{Old Answers Need Old Edges}
\label{sec:intro-snapshot}
In addition to querying the latest states, many applications now also require querying earlier states of a vector collection.
For example, agent memory services such as Google Cloud Memory Bank~\cite{GoogleMemoryBank} expose similarity search over long-term memories along with revisions that can be inspected or rolled back~\cite{GoogleMemoryBankRevisions, GoogleMemoryBankFetch}.

Supporting such \textit{historical queries} requires versioning support in HNSW where the index can search based on a given timestamp. 
To do so, a versioned HNSW index must preserve not only historical vector data, but also historical graph topology which is reshaped by each update batch:   
inserting vectors link new nodes to existing nodes, which may rewrite their adjacency lists to bound degrees and preserve graph quality. 
Meeting this requirement presents two challenges for a multi-versioned HNSW index. 
\textbf{(1)} The index should retain high-performance for queries targeting the latest version which is still likely the most accessed.  
Maintaining historical state should add little to the cost of those queries. 
\textbf{(2)} The index should minimize memory usage while keeping historical connectivity to retain the recall of every version. 

Existing solutions to versioning in HNSW use either na\"ive versioning or fine-grained versioning~\cite{TANNS, TANNSTKDE}, and still present undesirable tradeoffs on memory efficiency and performance. 
Specifically, the former duplicates entire HNSW indexes per update batch; 
the application tracks and selects the desirable version (i.e., index) to access. 
This trivially retains the same high performance for latest version queries, but bloats memory significantly. 
For example, our experiments (details later) show that retaining 20 versions of BIGANN~\cite{BIGANN} can lead to 90.5\% of duplicated node storage. 
The latter~\cite{TANNS,TANNSTKDE}
versions graph topology by keeping timestamped neighbor lists within one graph and allows a query to target the state after any individual operation.
While such fine granularity supports historical queries with the capability to target any historical state after an operation, it comes at the significant tradeoff of lower query performance. 
Our experiments (more details in Section~\ref{sec:eval}) show that fine-grained versioning can perform as much as $\sim$2$\times$ slower than na\"ive versioning.

\subsection{What Really Changes Between Versions?}
\label{sec:intro-redundancy}


We observe that both prior kinds of approaches retain more than necessary. 
Na\"ive versioning stores every vector again in each version, yet many updates may only modify adjacency lists without updating vector data. 
Fine-grained versioning as represented by TANNS~\cite{TANNS} shares vectors but eagerly materializes version states after each graph modification. 
However, historical queries may cover only a limited set of historical versions. 
We note that between versions, their states differ mostly in adjacency lists and such differences are often small because a changed list keeps most of its neighbors.
This means fine-grained versioning is often an overkill, wasting the additional memory dedicated to maintaining additional versions, and adding additional performance overhead on the critical path by requiring latest version queries to also go through historical version states.  

Based on these observations, we propose \name, a multi-versioned HNSW index that retains performance as if querying on vanilla HNSW, while efficiently handling historical queries and mitigating memory usage. 
To maintain high performance of querying the latest version, \name keeps the latest state of each adjacency list as in typical HNSW implementations that use fixed-size nodes~\cite{HNSW}. 
This way, queries on the most recent version can read in place without additional overhead.

Similar to prior work on fine-grained versioning, \name stores each vector once in a physical node shared by all versions. 
However, instead of eagerly materializing all physical versions, we propose to retain earlier index states using \textit{reverse deltas} which  
record only the positions at which the older list differs from the newer one. 
A historical query then ``rewinds'' to an earlier adjacency list on demand, only when its search visits that list. 

Our evaluation using a variety of datasets across BIGANN, DEEP and GloVe shows that \name reduces memory usage by $\sim$45--86\% than state-of-the-art. 
At recall 0.99, \name speeds up queries by up to $\sim$40--60\% over the retained versions. 

\subsection{Contributions}
\label{sec:contributions}
This paper makes the following contributions:
\begin{itemize}[leftmargin=*, topsep=3pt, itemsep=2pt, parsep=0pt]
\item We revisit the versioning support of HNSW indexes and quantify sources of redundancy in existing approaches (na\"ive versioning and fine-grained versioning). 
\item Based on our analysis and observation, we advocate to lazily materialize historical version states on demand and propose the idea of reverse deltas to facilitate historical queries.  
\item We build \name based on the idea of reverse deltas to achieve the dual-goal of high query performance and low memory consumption.  
\item We provide a comprehensive evaluation of \name and state-of-the-art baselines.
\name is available at \url{\vldbavailabilityurl}.
\end{itemize}

\section{Background and Motivation}
\label{sec:bg}
In this section, we first give the necessary background on HNSW, then give the context and assumptions of our work, and motivate our work by examining existing approaches. 

\subsection{Hierarchical Navigable Small World Indexes}
\label{sec:bg-hnsw}

\begin{figure}[t]
\centering
\includegraphics[width=\columnwidth]{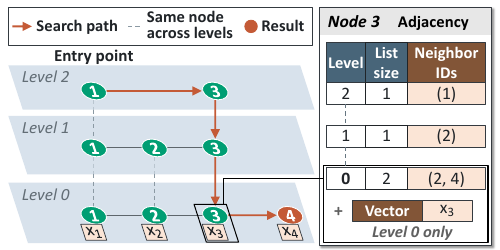}
\caption{HNSW overview. Level 0 covers every indexed vector, while upper levels become increasingly sparse, covering smaller subsets. 
To search for vector with an external label $x_3$ and internal ID $3$, the application starts from node $1$ at the highest level 2, and then follows node $1 \to 3$ at level 2. 
Since it finds no closer node at level 1, the search descends to level 0, following node $3 \to 4$.}
\label{fig:hnsw-overview}
\end{figure}

In graph-based approximate nearest neighbor search, vectors are represented as graph nodes which are interconnected by edges. 
This is typically implemented using adjacency lists. 
Each graph node employs an adjacency list, which holds the IDs of the node's neighbors. 
On top of this basic graph structure, akin to skip lists, HNSW~\cite{HNSW} adds sparser upper levels with longer edges.
Figure~\ref{fig:hnsw-overview} illustrates the idea with three levels. 
Here, level 0 at the bottom includes all the indexed vectors, where each upper level is sparser, providing shortcuts to lower levels. 
Given an input vector, the search process starts from the entry point at the top level of the index. 
It then uses the closest node found at each level to begin the search in the next level. 
This way, the search moves greedily toward nodes closer to the query vector and keeps the best candidates found~\cite{HNSW,DiskANN,BatANN}. 
As a result, the connectivity of each level as recorded by adjacency lists at each level determines which candidates a query can reach, eventually determining query result quality.

Instead of using direct vector data as input in search operations, some designs in practice~\cite{hnswlib} allow the application to address vectors using external labels. 
Such external labels are assigned to each vector by the index and are visible to the application. 
Internally, each HNSW node is assigned an ID, which is then associated with its external label. 
A vector replacement then gives an existing external label a new vector.
In this work, we keep such external label and internal ID setup, but add versioning on top of them. 

An insert operation proceeds by first searching for candidate neighbors. 
At the lowest level (0) which includes all vectors, the insert operation creates a new node for the new vector, and links it with its selected neighbor nodes.  
After inserting into level 0, we move probabilistically upwards to set up the sparser, higher levels. 
During this process, adjacency lists at each level may be rewritten/adjusted to maintain bounded degree and graph quality~\cite{HNSW}. 
An insertion whose final insertion level is above the current top level makes its top-level node the new entry point.

\subsection{Batch-Updated HNSW and Versioning}
While an HNSW index could be used as if it were a traditional OLTP index to accept individual updates, in practice many applications ingest changes to an HNSW index in batches, which is the focus of this work. 
For example, a product catalog application may add a batch of new items and revise descriptions during a nightly refresh. 

\textbf{Batch-based versioning.}
A batch takes effect as a whole and a query should see the vector collection either before or after the batch.
Each completed batch $B$, together with the existing vectors that were not replaced by $B$, forms a version of the index. 
For each batch, we assume that it is assigned a version ID.\footnote{Drawn from a counter maintained by the application or the index; our current implementation uses the former for simplicity.} 
Version IDs increase monotonically, so a later batch would have a greater version ID. 
Subsequently, each new vector or vector replacement carries the version ID of its batch, and updates can apply only to the most recent version.

\textbf{Historical top-k queries.}
\label{sec:bg-historical}
Adding versioning support to vector search requires a query to observe the collection as of its snapshot.
A query specifies the \emph{target version} along with the input query vector.
Given a query vector, a target version ID $t$ and a desired result count $k$, a top-$k$ query then returns from the index up to $k$ eligible external labels (not deleted or replaced by that version) and their distances that carry the highest version IDs preceding $t$. 
In the aforementioned catalog example, a search may read the most recent catalog, and a historical query would specify an earlier one.
An analyst may rerun a fixed set of searches against every retained version to find the night a product dropped out of the results, or try a new search against the catalog at a specific version. 

The target version determines the entry point, the vector payloads and adjacency lists used during traversal, and which reached vectors are eligible results.
For example, in Figure~\ref{fig:hnsw-overview}, node 3 has neighbors $(2,4)$ at level 0, and the query shown reaches its nearest neighbor, node 4, through node 3.
Suppose a batch inserts a new node, node 5, and the HNSW heuristic turns node 3's adjacency list into $(2,5)$.
Node 4 is still the right answer for a query on the earlier version, but the latest graph no longer holds the edge from node 3 that led to it.
Answering the query as the earlier version did requires node 3's earlier list.
We call the state of one adjacency list at a version its \emph{local state}.
Preserving the earlier graph requires the preceding adjacency list as well as the vector payloads it references.

\subsection{State-of-the-Art and Motivation}
\label{sec:bg-prior}

\begin{figure}[t]
    \centering
    \includegraphics[width=\columnwidth]{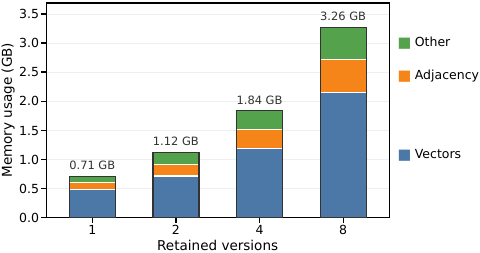}
    \caption{Memory usage of naive versioning, by component. Naive versioning keeps an independent index per version, here on BIGANN for $V \in \{1,2,4,8\}$ retained versions, where the first 1M BIGANN vectors are divided into $V$ equal batches and version $i$ holds all vectors inserted through batch $i$.
    Each bar splits the measured total into vectors, adjacency lists at every level, and other, which covers the rest, including the external labels.}
    \label{fig:version-overhead-motivation}
\end{figure}

\noindent\textbf{Naive versioning.}
This approach retains an independent HNSW index for each graph version, which contains that version's vectors and graph states. 
The application then selects the corresponding index to access based on the target version. 
As mentioned earlier, this approach duplicates vector storage across versions even when some vector payloads or adjacency lists are identical across versions, bloating memory usage.  
Figure~\ref{fig:version-overhead-motivation} shows the memory usage breakdown under different numbers of retained versions over the BIGANN~\cite{BIGANN} dataset (detailed setup in Section~\ref{sec:eval}). 
As shown in the figure, vectors make up most of each bar and most of its growth as versions are added. 
With 20 versions of one million vectors, na\"ive versioning stores 10.5 million nodes, and 90.5\% of them repeat a node that an earlier version already holds.

We observe two reasons such memory bloats. 
First, a change to connectivity does not require another copy of a vector.
In the example shown in Figure~\ref{fig:hnsw-overview}, node 3 needs a different adjacency list after the insertion, but its own vector can be shared by both graph versions.
Second, graph versions need not differ at every node or in every entry of an adjacency list that changes.
Lists that are not changed can serve both versions.
Even the changed list in the example, $(2,5)$, keeps node 2, and measured lists keep most of their neighbors.

\textbf{Fine-grained versioning.}
This approach keeps one graph and versions individual operations.
We take TANNS~\cite{TANNS}, a representative HNSW index in this category as the baseline. 
It versions HNSW's adjacency lists and accepts updates as they arrive.
Each insertion or deletion receives its own timestamp, and vectors are shared across timestamps to avoid the same memory bloating issue found in na\"ive versioning. 
TANNS assumes exactly one vector becomes valid or invalid at each timestamp, and every operation forms a state that a query can name.
Its timestamp graph retains every neighbor list at each node and level, and a query selects the applicable list by binary search.
While na\"ive versioning keeps the latest state of an adjacency list in an unmodified HNSW index where a query reads it directly, TANNS keeps it within their timestamped history. 
So a query selects or assembles it at every visited node as it does any earlier state.

\textbf{Motivation.}
Prior approaches have two remaining problems that a new versioned HNSW index should solve.
\textbf{(1)} Na\"ive versioning stores too much redundant data (i.e., vector payloads).
Because a change to connectivity leaves a vector unchanged, versions can share unchanged vectors and keep separate copies only of replaced payloads.
Since graph versions differ only at the lists an update changes, adjacency history needs to be retained for those lists alone.
\textbf{(2)} Fine-grained versioning trades off low memory consumption by keeping the version state after each vector insert. 
In the applications we target, a query reads only completed batches, and such fine-grained versioning is unnecessary.
This calls for a design with coarser versioning. 
It must also meet the design challenges of reusing unchanged vectors and adjacency lists, without making historical state expensive to reach or adding unnecessary work to queries on the latest version.
\name balances the two approaches by versioning the graph at batch boundaries.

\begin{figure*}[t]
\centering
\includegraphics[width=\textwidth]{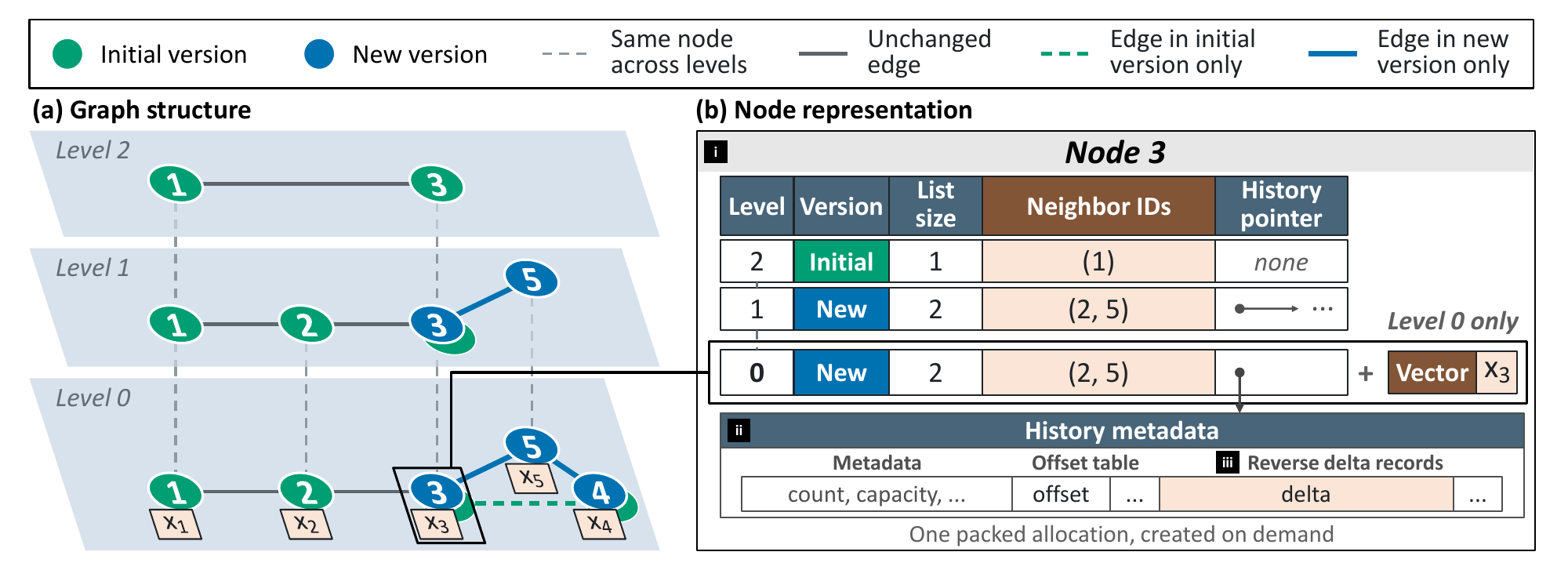}
\caption{\name overview. (a) Nodes are shared across versions, and each node keeps its one vector ($x_1$ to $x_5$) with its level-0 list. Front and offset discs show latest and retained local states. Solid gray edges are unchanged, the dashed green edge exists only in the initial version, and blue edges exist only in the new version. (b) \updatestep{i} Each level has its own adjacency list, version (the version at which the list took effect) and history pointer, while vector $x_3$ is stored once. \updatestep{ii} Metadata and offsets locate \updatestep{iii} reverse deltas in one allocation.}
\Description{Panel a shows the shared nodes across three HNSW levels in two versions. Green marks the initial version and blue the new version. Node 5 is new at levels 1 and 0. Node 3 at levels 1 and 0 and node 4 at level 0 show a blue disc in front of a green disc. Gray edges are unchanged, a dashed green edge between nodes 3 and 4 exists only in the initial version, and blue edges to node 5 exist only in the new version. Each node at level 0 carries one small vector cell on its lower edge, x1 to x5. Panel b shows node 3's latest lists at levels 2, 1 and 0, their versions and history pointers, and its single vector x3. Roman step i marks the node representation, ii the history metadata and offset table, and iii the reverse delta records. A line with no arrowhead joins node 3's level 0 row in panel b to node 3 at level 0 in panel a.}
\label{fig:design_overview}
\end{figure*}

\section{Design Objectives}
\label{sec:overview}
The challenges identified in Section~\ref{sec:bg} set three design objectives for versioned HNSW:
\begin{itemize}
\item Retain the structure of each graph version. 
This allows supporting approximate nearest neighbor search at any retained version using the entry point, vectors, connections, and result visibility that were applicable to the target version.

\item Keep queries on the latest version fast and the overhead of historical queries low, while maintaining desirable query metrics, such as recall. 

\item Minimize memory consumption dedicated to both storing vector data and version states.  
\end{itemize}

\section{\name Design}
\label{sec:design}
In this section, we describe how \name achieves the aforementioned desirable properties. 
We first give an overview, and then describe the structure and operations of \name in detail. 

\subsection{Overview}
\name performs versioning at update batch boundaries, i.e., each batch of updates (vector insert/delete/replacement) generates a new version. 
As new versions are created, \name recomputes the adjacency lists to preserve the history of the evolving graph.

\textbf{Graph structure.}
Each adjacency list keeps its latest neighbor list in place and retains earlier adjacency lists in the form of reverse deltas as shown in Figure~\ref{fig:design_overview}. 
When an application replaces a vector, \name stores the replacement in a new node with the same external label and retains the original node for historical queries.
Using this structure, a historical query can assemble its target view one adjacency list at a time, and the graph of a target version can combine local states established at different versions.
The query reads the latest adjacency list directly if it applies to the target version, and otherwise reconstructs the required earlier list from reverse deltas into a per-thread temporary buffer.
Importantly, the latest lists stay in place, allowing \name to provide versioning support without sacrificing performance of queries targeted at the latest version. This will be discussed in detail in Section~\ref{sec:historical-search}.


\textbf{Node representation.}
\name uses fixed-size nodes and each of them stores one immutable vector and keeps a separate adjacency list at each HNSW level.
Beside the latest adjacency list, \name records the version at which the list took effect and a pointer to its history.
At~\updatestep{i} in Figure~\ref{fig:design_overview}(b), each of node 3's levels has its own list, version and history pointer, and its vector is stored once, outside the history.
Its level-0 history pointer reaches the metadata at \updatestep{ii}, which locates the reverse delta records at \updatestep{iii}.
Retaining an earlier adjacency state adds connection history without copying the vector or creating another node.
Because an internal node ID always names the same vector, a retained list stays valid in every version that uses the vector.

The external label identifies the application object, and the label mapping points to the node that holds its latest vector.
A vector replacement assigns a new vector to that label by inserting a new node. The predecessor keeps its original vector and label for earlier versions. 
A node retired by a vector replacement or deletion records its retirement version, from which it is no longer an eligible result. Retired nodes stay in place, since graph connections may still reference them. We will discuss the behavior of insertions, deletions, and replacements in more detail in Section~\ref{sec:history-maintenance}.


\subsection{Querying Historical Graph Versions}
\label{sec:historical-search}

\begin{figure}[t]
\centering
\includegraphics[width=\columnwidth]{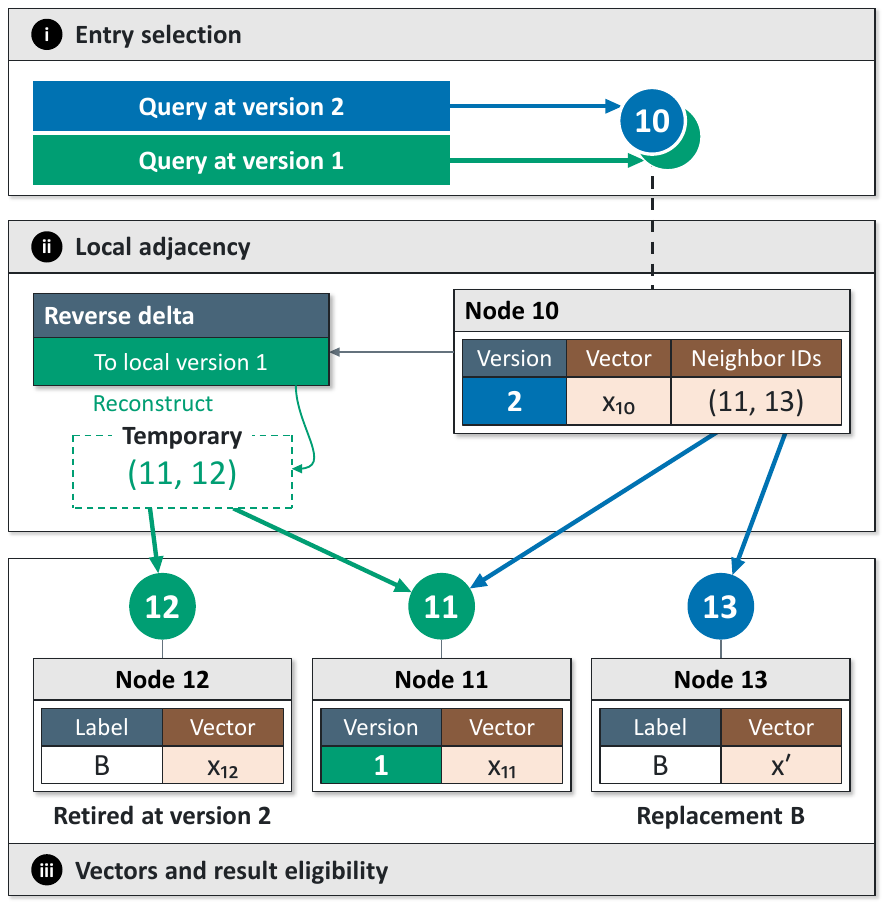}
\caption{\name query traversal. An arbitrary set of four nodes (10, 11, 12, and 13) illustrates how \name serves queries for versions 1 and 2. All operations through version 2 have completed, including replacement of B's vector. The illustrated query accesses are at level 0. $x_n$ is node $n$'s vector. $x'$ is B's replacement vector at node 13. \figstep{i} Both queries use node 10 as their entry point, with upper levels omitted. \figstep{ii} The query at version 2 reads node 10's stored adjacency list, while the query at version 1 applies the reverse delta to reconstruct its earlier adjacency list in temporary space. Both queries reuse node 11's local state from version 1. \figstep{iii} Node 12's original vector and node 13's replacement vector provide the respective B candidates. Node 12 is retired at version 2.}
\label{fig:historical-query}
\label{fig:history-evolution-query}
\end{figure}

A historical query applies HNSW's approximate search to the graph of its target version.
That version remains fixed throughout traversal and determines three things: the entry point, the adjacency list used at each visited node and level, and result visibility.
Figure~\ref{fig:historical-query} shows them in turn at \figstep{i} to \figstep{iii}, for queries at versions 1 and 2 after a vector replacement.
Algorithm~\ref{alg:historical-query} summarizes the query.

\begin{algorithm}[t]
\caption{Historical query at target version $v$}
\label{alg:historical-query}
\small
\begin{algorithmic}[1]
\Require query vector $q$, target version $v$, result count $k$
\Ensure up to $k$ external labels and their distances
\State $e \gets$ the entry point active at version $v$
\For{$\ell \gets$ insertion level of $e$ \textbf{down to} $0$}
  \State search $\ell$ from $e$ for the nodes closest to $q$, using \Call{SelectList}{$n,\ell,v$} as the list of each visited node $n$
  \State $e \gets$ the closest node found at $\ell$
\EndFor
\State \Return the labels and distances of the $k$ closest reached nodes not retired at or before $v$
\Function{SelectList}{$n,\ell,v$}
  \State $N$ $\gets$ the stored list of $n$ at $\ell$
  \State $w \gets$ the version of $N$
  \State \textbf{if} $w \le v$ \textbf{then return} $N$
  \State copy $N$ into the per-thread temporary buffer
  \While{$w > v$}
    \State apply the next older reverse delta to $N$
    \State $w \gets$ the preceding version ID of that delta
  \EndWhile
  \State \Return $N$
\EndFunction
\end{algorithmic}
\end{algorithm}

\textbf{Selecting adjacency lists and prefetching on top of fixed-size node layout.}
At each visited node and level, the query uses the latest local state at or before its target version (SelectList in Algorithm 1). To hide the cache misses of traversal, \name prefetches the data of each node one step before the search uses it.
While scanning the adjacency list of the node it expands, the search issues a prefetch for the vector of neighbor $j+1$ before computing the distance to neighbor $j$.
The memory latency of each prefetch thus overlaps the work of the current step.
Issuing prefetches this early requires the address of the data to be known before the node is read.
\name therefore keeps each vector and the latest adjacency list of each level at fixed offsets within a fixed-size node, and stores older states in a separate history buffer (Figure~\ref{fig:design_overview}(b)).
Every prefetch address then follows from the neighbor ID by arithmetic alone. A query on the latest version reads every prefetched list in place. A historical query also benefits.
The version of each latest list sits beside the list and arrives with it, so the check at line 9 of Algorithm 1 does not miss. When the latest list does not apply, reconstruction starts from that same prefetched list and follows the history pointer to one packed allocation. It then writes into a per-thread buffer that stays in cache across visited nodes.
Without this layout, prefetching would be hard to apply. Suppose a node stores its versions one after another. The position of the state a query needs is then known only after the node is read. A prefetch of the node's start brings in the oldest state, which a query on a recent version does not use, and locating the right state first requires loading the node itself. The miss that prefetching should hide returns to the critical path.

A query starts from the entry point that was active at its target version, since a later one may not belong to that version's graph.
At \figstep{i} in Figure~\ref{fig:historical-query}, both queries start from node 10.
At \figstep{ii} in Figure~\ref{fig:historical-query}, node 10's stored list (11, 13) took effect at version 2.
The query at version 2 reads it in place, and the query at version 1 reconstructs the earlier list (11, 12), which keeps node 12 reachable.
Node 11's stored list took effect at version 1, and both queries read it in place.
The query at version 1 thus combines reconstructed and stored lists in one traversal.

\textbf{Result visibility at the target version.}
Each node that traversal reaches supplies its own vector for distance computation.
Nodes retired by a vector replacement or deletion at or before the target version are excluded from the results but can still be traversed.
Traversal cannot reach a node created after the target version, because a node created at version $c$ appears only in local states at version $c$ or later, and the entry point of each version was created at or before it.
At \figstep{iii} in Figure~\ref{fig:historical-query}, the query at version 1 evaluates node 12's original vector and can return its stored label B.
The query at version 2 evaluates B's replacement vector at node 13 instead.
Because each node keeps its label and vector, historical queries need no historical copy of the label mapping.


\subsection{Preserving History During Updates}
\label{sec:history-maintenance}

\begin{samepage}
A batch holds insertions, vector replacements and deletions, and the application supplies its version ID, which we call the batch version.
Algorithm~\ref{alg:batch-update} summarizes the three operations, each of which must leave every earlier version searchable.
\end{samepage}

\begin{algorithm}[t]
\caption{Batch operations at version $b$}
\label{alg:batch-update}
\small
\begin{algorithmic}[1]
\Require vector $x$, label $a$, version $b$, index top level $T$
\Function{Insert}{$x,a,L$}
  \State \textbf{if} insertion level $L$ is not given \textbf{then} draw it at random from an exponentially decaying distribution
  \State $u \gets$ new node with $x$ and $a$, its lists at version $b$
  \For{$\ell \gets \min(L,T)$ \textbf{down to} $0$}
    \For{each neighbor $n$ selected from the candidates at $\ell$}
      \State $N \gets$ the list of $n$ at $\ell$ with $u$ added, pruned when full
      \State \textbf{if} stored list predates $b$ \textbf{then} retain it as a reverse delta
      \State \textbf{else} repair the latest delta against $N$
      \State store $N$ in place at version $b$
    \EndFor
  \EndFor
  \If{$L > T$}
    \State retain the entry point with the version at which it took effect
    \State make $u$ the entry point
    \State $T \gets L$
  \EndIf
  \State \Return $u$
\EndFunction
\Function{Delete}{$a$}
  \State record $b$ as the retirement version of the node of label $a$
\EndFunction
\Function{Replace}{$x,a$}
  \State $p \gets$ the node of label $a$
  \State $u \gets$ \Call{Insert}{$x,a$, insertion level of $p$}
  \State \Call{Delete}{$a$}
  \State point $a$ at $u$
\EndFunction
\end{algorithmic}
\end{algorithm}

\textbf{Insertion.}
An insertion adds a node for the new vector and links it into the graph.
At each level from its insertion level down to level 0, it searches for candidate neighbors and selects some of them. It then adds the new node to the adjacency list of each selected neighbor and prunes that list when it is full.
The new node has no earlier state to retain.
Its own lists take effect at the batch version, and no query at an earlier version can reach it (Section~\ref{sec:historical-search}).

The lists of the selected neighbors need care, because earlier versions still search them.
If a neighbor's stored list took effect at an earlier version, \name retains that neighbor's preceding list as a reverse delta before storing its new list in place.
If the stored list already took effect at the batch version, an earlier operation of the same batch has retained the state before the batch, and \name repairs that delta against the new list (Section~\ref{sec:reverse-deltas}).
A list therefore gains at most one reverse delta per batch, however many operations of the batch touch it.

If an insertion makes its node the new entry point, \name retains the previous one with the version at which it took effect, at most once per version.

Figure~\ref{fig:design_overview} shows an example of \name with two versions. 
The initial version has three levels of nodes (in green color), and inserting node 5 (for vector $x_5$) creates a second version (in blue color). 
As a result of the new insert, a new version is created for nodes 3 and 4 at level 0, and node 3 at level 1; 
no new node is added in level 2. 
A historical query on the initial version (green color) that reaches node 3 at level 0 reconstructs the earlier list $(2,4)$ and finds the edge to node 4, while a query on the latest version reads $(2,5)$ in place without additional overheads.

\textbf{Deletion.}
A deletion records the batch version as the node's retirement version.
The node keeps its vector and its adjacency lists, the lists of its neighbors still point to it, and the deletion adds no reverse delta.
A query at an earlier version can still return the node, and a query at the retirement version or later traverses it without returning it, as design objective~(1) requires.

Leaving the graph topology unchanged makes a deletion cheap to apply but leaves retired nodes on the routes of a search.
This is necessary because a node that is ``deleted'' can still participate in routing. 
As a result, retired nodes are reclaimed (i.e., return to the memory allocator for reuse) only when no queries will ever need them.  
This can be done by a compaction mechanism that is triggered periodically as the application sees fit, which we leave to future work.  
We measure this tradeoff in Section~\ref{sec:eval-deletions}.

\textbf{Vector replacement.}
\name never overwrites a stored vector, because historical queries still require it.
It applies a replacement as an insertion of the new vector at the insertion level of its predecessor, followed by a deletion of that node, and then points the label at the new node.
The new node cannot exceed the top level of the index, and a vector replacement therefore never changes the entry point.
The predecessor keeps its vector, label and connections, and a query at an earlier version returns it under that label.
A query at the batch version or later returns the new node and can still traverse the predecessor.

\subsection{Reverse Deltas and Space}
\label{sec:reverse-deltas}

For one node at one HNSW level, let $O$ be the older adjacency list and $N$ the newer list.
\name inherits ordered adjacency lists from HNSW, and a reverse delta therefore restores neighbors by position rather than as a set.
\name stores $N$ in place and retains a reverse delta that reconstructs $O$ from $N$.
The delta holds the preceding version ID, the older length $|O|$ and replacements $(i,u)$, each giving the older neighbor $u$ at zero-based position $i$.
It records a replacement for every position of $O$ at which $N$ differs or is too short.
An unchanged list or a pure append therefore needs no replacements, while reordering the same neighbors needs one for each moved position.

\begin{figure*}[t]
\centering
\includegraphics[width=\textwidth]{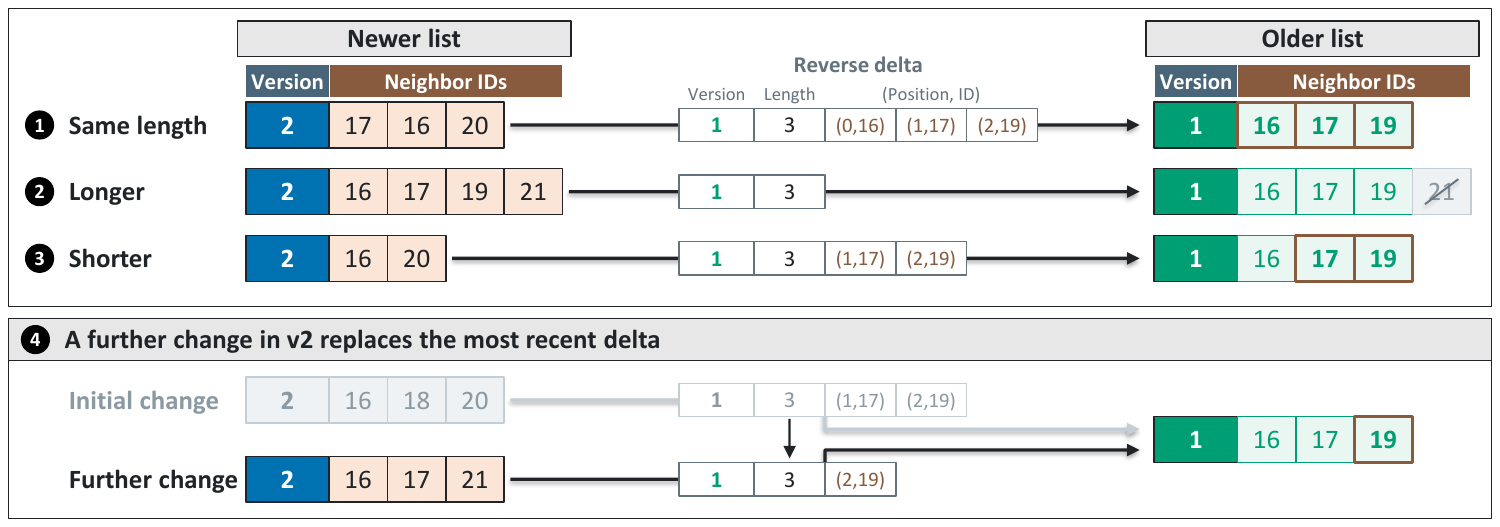}
\caption{Reverse delta encoding, application, and repair for an adjacency list. The older list is $(16,17,19)$ at version 1. Cases \figstep{1} to \figstep{3} reconstruct that list from newer lists of equal, greater, and smaller length. Recorded replacements restore changed or missing positions, and the older length determines the returned prefix. Positions are zero based. \figstep{4} Further changes within version 2 replace the delta while preserving the same version-1 list. A position that again matches the older list no longer needs a replacement.}
\label{fig:adjacency-reconstruction}
\label{fig:history-maintenance}
\end{figure*}

\textbf{Applying a reverse delta.}
Applying a delta copies $N$, writes each recorded older neighbor back at its position and keeps the first $|O|$ entries.
The stored adjacency list stays unchanged.
Figure~\ref{fig:adjacency-reconstruction} shows three independent cases.
At \figstep{1}, the newer list $(17,16,20)$ differs at all three positions, and the delta therefore restores all three.
At \figstep{2}, the newer list $(16,17,19,21)$ needs no replacements, since keeping length 3 drops the extra neighbor 21.
At \figstep{3}, the newer list $(16,20)$ needs neighbor 17 at position 1 and the missing neighbor 19 at position 2.
Because replacements follow positions rather than membership, extensive reordering can make a delta larger than a full list.

\textbf{Repairing a delta within one version.}
An adjacency list can change again within the same version, and the state to retain is still the one before that version. \name therefore encodes that state against the new list and replaces the latest delta.
At \figstep{4} in Figure~\ref{fig:history-maintenance}, the list $(16,18,20)$ at version 2 needs replacements $(1,17)$ and $(2,19)$ to retain the version-1 list $(16,17,19)$.
After a further change within version 2, the list is $(16,17,21)$, and the new delta needs only $(2,19)$, since position 1 matches again.

\label{sec:space}
\textbf{Space.} \name stores each vector and each latest list once per node, as HNSW does. Versioning adds a version and a history pointer to every list and a retirement version to every node. Each of these three fields takes 8 bytes, which makes a node of \name 24 bytes larger than an HNSW node at level 0, the row with the vector at \updatestep{i} in Figure~\ref{fig:design_overview}(b), and 16 bytes larger at each upper level. At $M=16$, the level-0 layout takes 164 bytes plus the vector, against 140 bytes in HNSW, where $M$ is the number of connections HNSW establishes for an inserted node.

Because a further change within one version replaces the latest delta, a list gains at most one reverse delta per version. An insertion changes only the lists of the neighbors it selects, at most $M$ at each level. The index therefore holds at most $M$ reverse deltas per inserted node and level, however the insertions are divided into batches. Each reverse delta takes 13 bytes for its version ID, older length and replacement count, plus 5 bytes for each replacement $(i,u)$. History is allocated on demand. A list has no packed history buffer (all its retained states in one buffer) until a later version first changes it, and the buffer doubles when it fills. Vector replacements accumulate nodes, and \name reclaims neither history nor retired nodes in our evaluation. Section~\ref{sec:eval-memory} measures the resulting memory usage.

\section{Evaluation}
\label{sec:eval}


In this section we experimentally answer the following questions:

\begin{itemize}
    \item Does the reverse delta reconstruction design effectively save memory compared to baselines?
    \item Does the fixed node layouts preserve query latency at high recall?
    \item Does \name design scale with number of versions and size of the dataset?
    \item How does each feature of \name contribute to latency and memory?
\end{itemize}

\subsection{Experimental Setup}
\label{sec:eval-setup}

\begin{figure}[t]
    \centering
    \includegraphics[width=\columnwidth]{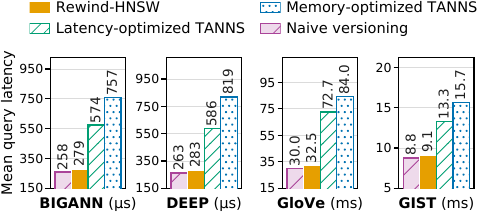}
\caption{Mean query latency on the latest version at recall 0.99, with 20 versions.}
    \label{fig:newest}
\end{figure}

We implemented \name on top of hnswlib~\cite{hnswlib}, a representative C++ implementation of HNSW. 
We perform experiments on a server an Intel Xeon Gold 6342 CPU and 256GB of memory.
All the code is compiled using GCC 11.4 with all optimizations enabled. 
For fair comparison, we follow prior work~\cite{TANNS} to let queries run one at a time on a single thread after the indexes are fully built. 

\textbf{Datasets.}
We use four 1M datasets: BIGANN~\cite{BIGANN}, DEEP~\cite{DEEP}, GIST~\cite{PQ} and the 200-dimensional GloVe vectors~\cite{GloVe,ANNBenchmarks}.
We use squared Euclidean distance to measure similarity between vectors. 
GloVe vectors are normalized to unit length, which makes this distance rank neighbors as cosine distance does.
Each dataset is inserted in 20 equal batches of new vectors that form 20 retained versions, which we use as the default setting. 
We observed similar trends on larger datasets, and so report results from these datasets.

\textbf{Workloads.}
We test both skewed and uniform workloads. 
Queries in the skewed workload bias towards more recent versions, reflecting applications that mostly read recent versions. 
Specifically, we set approximately 28\% of the queries to access the most recent version, following the classic zipfian distribution when $\theta\approx1$. 
Queries in the uniform workload access each version with equal probability, to stress the versioning mechanism in each benchmarked index. 
Each workload uses the standard query set provided with each dataset, with 10,000 queries for BIGANN, DEEP and GloVe and 1,000 for GIST.

\begin{figure*}[t]
    \centering
    \includegraphics[width=\textwidth]{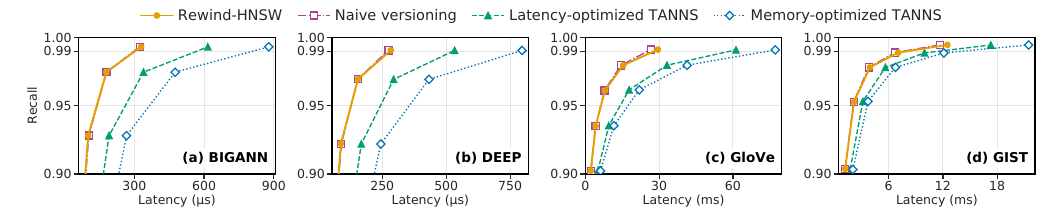}
\caption{Recall@10 against mean query latency using skewed queries over 20 versions.}
    \label{fig:latency-grid}
\end{figure*}

\textbf{Baselines.}
We compare \name with na\"ive versioning and fine-grained versioning.
Our implementation of na\"ive versioning keeps one HNSW index per version. 
Unless otherwise noted, it holds 20 indexes in memory and routes each query to the index of its target version.
For fine-grained versioning, we compare with two variants of TANNS~\cite{TANNS,TANNSCode}. 
The first is latency-optimized TANNS, which keeps every operation's state in its timestamp graph at the cost of memory.
The second is memory-optimized TANNS, which keeps the same states in a historic neighbor tree but uses compression to reduce memory usage.
The TANNS variants test whether \name also improves on indexes that already share vectors.
All indexes use the HNSW parameters $M=16$ and \texttt{efConstruction}${}=200$, and the same random seed.

\textbf{Metrics.}
For all experiments, we collect the mean query latency and recall@10. 
The former directly measures the time to answer one query averaged over the queries of a workload at recall 0.99. 
The latter measures the fraction of the exact ten nearest neighbors among vectors visible at the target version. 
Finally, we report the memory usage for each tested index after inserting the last batch. 

\begin{figure}[t]
    \centering
    \includegraphics[width=\columnwidth]{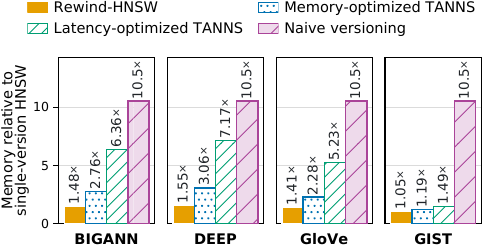}
\caption{Memory usage with 20 versions relative to a single-version HNSW index.}
    \label{fig:memory}
\end{figure}
\subsection{Latency on the Latest Version}
\label{sec:eval-latency}
On the latest version at recall 0.99, \name stays close to naive versioning on all four 1M datasets, with at most 8.3\% additional latency on its worst performing dataset GloVe (Figure~\ref{fig:newest}).
A query on the latest version reads every adjacency list it visits in place and reconstructs none. \name keeps these lists in HNSW's fixed-size node layout, which preserves direct addressing and prefetching. The additional latency is smallest on GIST, where computing distances between 960-dimensional vectors takes a larger share of each step.

On average, TANNS takes 2.10$\times$ and compressed TANNS 2.66$\times$ as long as naive versioning, and 1.95$\times$ and 2.48$\times$ as long as \name. Both TANNS variants select or assemble each visited node's list from timestamped history, on the latest version as on any other. TANNS finds the applicable list by binary search over the lists the node retains, and compressed TANNS assembles it from its historic neighbor tree and is the slower variant on all four datasets. The margin of \name over TANNS is wider here than on historical versions (Section~\ref{sec:eval-historical}), where \name reconstructs part of the adjacency lists it visits.

\subsection{Latency on Historical Versions}
\label{sec:eval-historical}
\label{sec:eval-workloads}
\noindent\textbf{Earlier versions against naive versioning.} Under skewed queries at recall 0.99, \name nearly matches naive versioning on all four datasets (Figure~\ref{fig:latency-grid}).
Under uniform queries, \name reads fewer of the adjacency lists it visits in place and thus pays more for reconstruction. However, even in its worst case, GloVe, it suffers only an additional 14.7\% latency.
Naive versioning gives each version a dedicated graph and avoids selecting adjacency lists, at 7.1$\times$ the memory usage of \name on average across BIGANN, DEEP and GloVe and 10.0$\times$ on GIST (Figure~\ref{fig:memory}, Section~\ref{sec:eval-memory}).
With the same insertion order and search width, the two return identical results for every uniform query on all four datasets.

\textbf{Earlier versions against TANNS.} At recall 0.99, TANNS takes 1.83$\times$ as long as \name under skewed queries, and compressed TANNS 2.47$\times$, both on average across the four 1M datasets (Figure~\ref{fig:latency-grid}). Under uniform queries, the ratios are 1.67$\times$ and 2.48$\times$.
On every dataset, the three systems first reach recall 0.99 at nearly the same search width.
Differences in latency therefore reflect the cost of each traversal step.
TANNS selects a timestamped list by binary search at every visited node, and compressed TANNS assembles the list from its historic neighbor tree (Section~\ref{sec:bg-prior}).

The advantage of \name over TANNS is larger under skewed queries, which mostly target recent versions and let \name read more of the adjacency lists it visits in place.
At recall 0.99, on average across the four datasets, \name reads in place 38\% of the adjacency lists a query visits under skewed queries, against 11\% under uniform queries, while both TANNS variants select or assemble a list at every visited node under both distributions.

Recent versions also hold more vectors, which raises absolute latency for every system. From uniform to skewed queries, \name slows less than naive versioning and TANNS on BIGANN, DEEP and GloVe. On GIST, all four systems take 1.37$\times$ as long on average at recall 0.99 under skewed queries as under uniform queries.

\subsection{Latency by Target Version}
\label{sec:eval-per-version}

\begin{figure}[t]
    \centering
    \includegraphics[width=0.95\columnwidth]{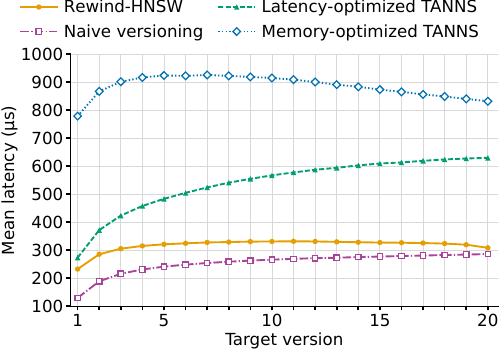}
\caption{Mean latency at search width 160 on BIGANN with 20 versions when queried under varying target versions.} 
    \label{fig:per-version}
\end{figure}
\begin{figure*}[t]
\centering
\includegraphics[width=\textwidth]{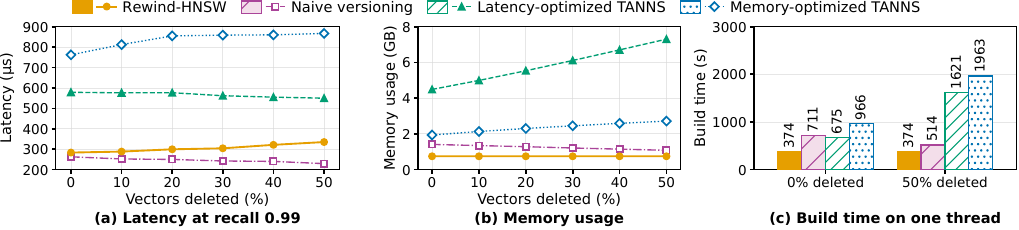}
\caption{Mean latency of uniform queries at recall 0.99 (a), memory usage (b) and build time on one thread (c) on BIGANN with two versions, by the share of its vectors deleted in version 2.} 
\label{fig:delete-latency}
\end{figure*}

Figure~\ref{fig:per-version} shows the latency of every BIGANN query at each of the 20 versions, at equal search width.
As later versions grow to contain all 1M vectors, search must cover a larger graph.
Naive versioning more than doubles, from 129.9~$\mu$s on version 1 to 286.3~$\mu$s on version 20.
\name rises less, from 232.7 to 308.8~$\mu$s.
A query on an early version reconstructs more of the lists it visits, since it undoes every later change to each of them, while a query near the latest version reads most lists in place.
\name takes 1.79$\times$ as long as naive versioning on version 1, and the gap narrows with each version to 1.08$\times$ on version 20.

TANNS selects each visited list from its timestamped history at every version, and this cost does not shrink near the latest version.
It takes 1.18$\times$ as long as \name on version 1, and the gap widens until TANNS takes 2.04$\times$ as long on version 20.
Compressed TANNS assembles every visited list from its neighbor intervals and takes 2.62$\times$ to 3.35$\times$ as long as \name at every version.

\subsection{Memory Usage}
\label{sec:eval-memory}

After 20 completed batches, \name uses on average 86.9\% less memory than naive versioning on the four 1M datasets. On BIGANN, DEEP and GloVe, it uses 76.0\% less than TANNS and 44.6\% less than compressed TANNS (Figure~\ref{fig:memory}).

\textbf{Why retaining versions is cheap.}
\name stores each node and its vector once and records history only at the adjacency lists that updates touch.
An insertion batch changes only a few neighbors of each list it touches.
Across the four datasets, the average reverse delta replaces 3.49 neighbors in lists that average 21.2 neighbors, and the packed reverse deltas take on average 31.4\% of the bytes that whole copies of the changed lists would take.
Apart from this history, the node layout of \name adds only 24 bytes to an HNSW node at level 0 (Section~\ref{sec:space}).
As a result, \name stores 20 retained versions in only 1.48$\times$ the memory of a single-version HNSW index on average across BIGANN, DEEP and GloVe.

\textbf{What the other systems retain.}
Naive versioning repeats every earlier vector and its graph state in each later version.
TANNS already shares vectors within one graph, yet on BIGANN, DEEP and GloVe it uses 4.2$\times$ the memory of \name on average, and compressed TANNS uses 1.8$\times$.
Per node, the memory usage beyond the vector itself ranges from 593 to 679 bytes for \name on these three datasets, against 4,131 to 4,668 bytes for TANNS and 1,543 to 1,587 bytes for compressed TANNS.
Because \name forms versions at batch boundaries, it keeps at most one retained state per adjacency list per batch and encodes the differences between those states as reverse deltas.
The TANNS graphs instead retain the neighbor list produced by every individual operation, and while compressed TANNS shrinks these lists, it still keeps the intermediate states within each batch.

\textbf{When vectors dominate.}
On GIST, a vector takes 3,840 bytes, against 512 on BIGANN, 384 on DEEP and 800 on GloVe.
Its 960-dimensional vectors make up most of every index, leaving adjacency history a small share. Consequently, when these vectors dominate, \name uses nearly the same memory as single-version HNSW.
GIST is where \name saves the most over naive versioning and the least over the TANNS variants: TANNS uses 1.42$\times$ the memory of \name, and compressed TANNS 1.13$\times$.

\subsection{Insertions and Deletions}
\label{sec:eval-filter}
\label{sec:eval-deletions}

\noindent\textbf{Price of insertions and deletions.}
\name retains at most one reverse delta per list per batch for its insertions, and a deletion changes no list (Section~\ref{sec:history-maintenance}).
TANNS stores a new full copy of each list that an insertion changes, and compressed TANNS records the change in its historic neighbor tree.
In both TANNS variants, a deletion also causes each neighbor of the deleted node to select new neighbors, and every such list is stored again in the same way.
In naive versioning, an insertion or a deletion only changes which vectors the index of the next version holds.

We study the effects of insertions and deletions between two versions as a base case. On BIGANN, version 1 inserts all vectors, and version 2 deletes a share of them chosen uniformly at random.
We vary the share of deleted vectors and measure its effect on the query latency, memory usage and build time of each system.

\textbf{Query latency.} We use uniform queries, which give each version the same number of queries, and report the latency at the first search width at which their recall reaches 0.99.
With nothing deleted, \name answers a query in 283.3~$\mu$s. Its latency rises to 334.9~$\mu$s with 50\% of the vectors deleted, 18.2\% above that with nothing deleted (Figure~\ref{fig:delete-latency}(a)), because the retired nodes stay on the routes of a search.
It stays above naive versioning (262.6 to 229.1~$\mu$s), whose index of version 2 holds only the surviving vectors, and below both TANNS variants at every share.

\textbf{Memory usage.}
From 0\% to 50\% deleted, the memory usage of \name stays at 0.74~GB, because a deletion records only the node's retirement version.
That of TANNS grows from 4.49 to 7.30~GB and that of compressed TANNS from 1.94 to 2.72~GB.
That of naive versioning falls from 1.41 to 1.08~GB, since its index of version 2 holds only the surviving vectors (Figure~\ref{fig:delete-latency}(b)).

\textbf{Build time.}
To measure build time, we build each index on one thread.
With nothing deleted, the builds take \name 374.0~s, TANNS 674.5~s, naive versioning 710.7~s and compressed TANNS 966.2~s.
With 50\% of the vectors deleted, the build of \name takes 373.7~s and that of naive versioning 513.9~s, while that of TANNS takes 1,621.3~s and that of compressed TANNS 1,962.5~s, 2.40$\times$ and 2.03$\times$ their builds with nothing deleted (Figure~\ref{fig:delete-latency}(c)).
The TANNS variants thus pay for deletions at build time, and \name at query time. 
However, the latency of \name remains below both TANNS variants at every share.

\textbf{Deletions over 20 versions.}
The findings of the two-version runs extend to 20 versions. 
Using BIGANN with 1M vectors inserted in 20 batches, we delete 10\% of the live vectors of the previous versions at random from the second batch onward (56.08\% of all vectors deleted by the end). 
The latency of \name changes little from 251.8~$\mu$s at no deleted vectors to 295.9~$\mu$s at 10\% per batch, while that of TANNS remains nearly the same, from 435.3 to 427.5~$\mu$s.
With more than half of all vectors deleted by the end, the latency of \name is still below that of TANNS.

\subsection{Impact of Data Scale}
\label{sec:eval-versions}

\begin{figure}[t]
    \centering
    \includegraphics[width=\columnwidth]{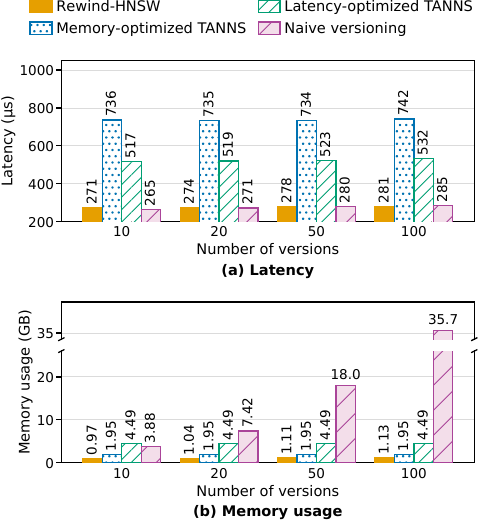}
\caption{Mean latency using skewed queries at recall 0.99 (a) and memory usage (b) under varying numbers of versions.}
    \label{fig:versions}
\end{figure}

\noindent\textbf{Varying the number of retained versions.} \name and naive versioning have comparable latency on BIGANN under skewed queries at recall 0.99 at 10, 20, 50 and 100 versions, and the latency of \name is comparable across these version counts (Figure~\ref{fig:versions}(a)).

\name uses the least memory at 10, 20, 50 and 100 versions, and more versions widen its margin over naive versioning (Figure~\ref{fig:versions}(b)).
From 10 to 100 versions, the memory usage of \name grows from 0.97~GB to 1.13~GB, and that of TANNS and compressed TANNS stays at 4.49~GB and 1.95~GB, since their histories follow the number of updates rather than the number of versions.
The memory usage of naive versioning grows from 3.88~GB at 10 versions to 18.0~GB at 50 and 35.7~GB at 100, or from 4.0$\times$ that of \name to 31.7$\times$.
In the 20-version setup, \name builds faster than both TANNS variants. Building 20 versions on BIGANN takes \name 1.07$\times$ the time of a single-version HNSW index over the same insertion batches, against 1.90$\times$ for TANNS and 2.72$\times$ for compressed TANNS.

The comparison with TANNS extends to 1,000 versions. With BIGANN inserted in 1,000 batches, each forming one version, the memory usage of \name grows to 1.22~GB, while that of TANNS and compressed TANNS stays at 4.49~GB and 1.95~GB. Under uniform queries at recall 0.99, TANNS takes 1.63$\times$ as long as \name and compressed TANNS 2.66$\times$. Even retaining 1,000 versions raises the memory usage of \name by only 17\% over the 20-version setup, and it remains below that of compressed TANNS, the memory-optimized variant. Its memory saving over both TANNS variants holds strongly even as the number of versions increases.

\begin{figure}[t]
\centering
\includegraphics[width=\columnwidth]{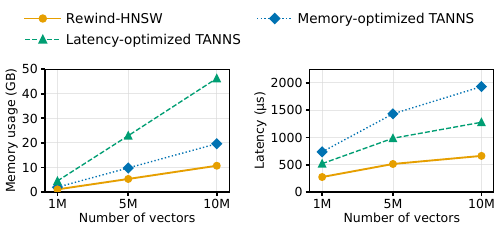}
\caption{Memory usage (left) and mean latency using skewed queries at recall 0.99 (right) of \name, latency-optimized TANNS and memory-optimized TANNS over 20 versions of BIGANN with 1--10M vectors.}
\label{fig:size}
\end{figure}

\begin{figure}[t]
    \centering
    \includegraphics[width=\columnwidth]{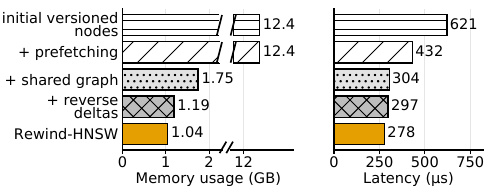}
\caption{Memory usage (left) and mean latency using skewed queries at recall 0.99 (right) of the ablation stages over 20 versions on BIGANN.}
    \label{fig:ablation}
\end{figure}

\textbf{Larger datasets.}
\label{sec:eval-large}
We repeat the 20-version setup on BIGANN with 5M and 10M vectors, inserted in 20 equal batches, and compare \name with TANNS and compressed TANNS.
The latency findings extend to larger datasets. \name remains faster than both TANNS variants with 5M and 10M vectors (Figure~\ref{fig:size}).
At recall 0.99 with 10M vectors, compressed TANNS takes 2.92$\times$ as long as \name under skewed queries and 2.90$\times$ under uniform queries, and TANNS 1.93$\times$ and 1.81$\times$.

Compressed TANNS uses 1.87$\times$ and TANNS 4.30$\times$ the memory of \name on BIGANN with 1M vectors, and 1.85$\times$ and 4.33$\times$ with 5M (Figure~\ref{fig:size}).
With 10M vectors, \name uses 10.7~GB, compressed TANNS 1.84$\times$ as much and TANNS 4.33$\times$, and the memory saving of \name holds at ten times the size.

Building the 20 versions with 5M vectors takes TANNS 1.89$\times$ as long as \name, and compressed TANNS 2.64$\times$.
With 10M vectors the ratios are 1.92$\times$ and 2.70$\times$, and the build time advantage of \name holds as the dataset grows.

\subsection{Ablation}
\label{sec:eval-ablation}
To show how much each feature contributes, the ablation follows the design of \name step by step (Figure~\ref{fig:ablation}). 
At every stage we measure memory usage and the latency of skewed queries at recall 0.99 on BIGANN.

\textbf{Initial versioned nodes.}
Initial versioned nodes are not the naive versioning baseline used in the previous experiments, which keeps one index per version.
This stage instead keeps all versions in one index, in which every node reserves space for 20 versions, each with its own copy of the vector and adjacency list.

\textbf{Prefetching.}
During a search, baseline HNSW prefetches the data of a neighbor before computing its distance, which reduces the cost of the cache miss incurred when the node is accessed.
Prefetching requires the address of that data to be computed directly from the neighbor ID.
In initial versioned nodes, each new version of a node is stored after the versions already there, and the search must read the node to find the target version.
The second stage keeps the latest version at the start of every node, which restores the prefetching of HNSW.
Prefetching lowers latency by 30.5\% and leaves memory usage unchanged.
\name preserves this direct addressing, since the latest adjacency lists remain in the fixed-size node layout of HNSW and history is stored separately, and every later stage prefetches as well.

\textbf{Sharing the graph.}
In the next stage, each vector is stored once, in a node that all versions share, and the node keeps its latest adjacency lists in place.
When a later batch changes a list, this stage retains the preceding state as a full copy of the list.
A list that no later batch changes is stored once, and a query on an earlier version reads, for each list it visits, the state that applies to that version.
Sharing the graph reduces memory usage by 85.9\% and lowers latency by 29.7\%.

\textbf{Storing reverse deltas.}
A full copy repeats every neighbor of the older list, although a changed list keeps most of its neighbors at their positions.
The next stage retains each preceding state as a reverse delta instead.
A reverse delta holds the version of the older list, its length, and each position at which it differs from the newer list together with the older neighbor at that position (Section~\ref{sec:reverse-deltas}).
A query on an earlier version rebuilds the list it needs by applying the deltas backward from the latest list.
A query on a recent version therefore reads a few small records where the previous stage reads a full copy of the list.
Replacing the full copies with reverse deltas reduces memory usage by a further 32.0\% at approximately the same latency.

\textbf{Packing the buffer.}
In the previous stage, each retained state of a list is allocated separately.
The last stage, which is \name, keeps all retained states of one adjacency list in a single packed buffer, which is allocated when a later version first changes the list and doubles when it fills (Section~\ref{sec:space}).
Packing the buffer reduces memory usage by a further 12.1\% and lowers latency by 6.6\%.
Both stages replay the same deltas, but the previous stage reaches each delta through a pointer to its own allocation, while the packed buffer holds a list's whole history in one allocation.
Across all stages, \name ends at 8.4\% of the memory usage of initial versioned nodes and has 55.2\% lower latency.

\section{Related Work}
\label{sec:related-work}

\noindent\textbf{Vector search over one current index.}
Recent systems adapt graph-based search to disaggregated memory~\cite{dHNSW}, SSDs~\cite{DiskANN}, and distributed execution~\cite{BatANN}.
Other systems build on inverted file indexes. FAISS accelerates billion-scale search on GPUs with product quantization~\cite{FAISSGPU}, and SPANN guides search in memory while keeping most vectors on SSDs~\cite{SPANN}.
Updatable indexes keep one index current as the collection changes.
FreshDiskANN keeps a deleted point in the graph for navigation, filters it from results, and later repairs the adjacency lists that point to deleted points in batches~\cite{FreshDiskANN}.
OdinANN writes each inserted vector directly into its on-disk graph index instead of buffering insertions in memory and merging them in batches~\cite{OdinANN}.
\name builds on HNSW and also retains the adjacency lists that its updates overwrite.

\textbf{Filtered ANN.}
Range-filtered indexes find the nearest neighbors among vectors whose attribute value falls in a query range.
SeRF's segment graph losslessly compresses the indexes of all ranges below a threshold at the size of a single index~\cite{SeRF}, and DSG maintains a dynamic segment graph as vectors arrive~\cite{DSG}.
With insertion order as the attribute, these ranges select the versions of an insertion-only stream, but one value per vector cannot exclude vectors that later deletions or replacements retire.
ACORN handles general predicates and labels~\cite{ACORN}, and a version can be written as such a predicate, but filtering one current graph does not recover the adjacency lists that later updates overwrote.
\name instead versions the graph topology as well as deletions and replacements, and a query follows the lists of its target version.

\textbf{Snapshots and versioned storage.}
pgvector adds HNSW indexes to PostgreSQL~\cite{pgvector}. Oracle AI Vector Search refreshes its HNSW graphs through incremental snapshots and journals~\cite{OracleAIVectorSearchGuide,OracleHNSWTransactionPersistence}.
\name instead keeps one graph for all retained versions.
MVCC delta storage keeps the current version of a tuple in the main table and older versions as deltas~\cite{MVCCEvaluation}.
The temporal graph database AeonG likewise keeps the latest versions of graph objects in its current storage and earlier versions in its historical storage, as deltas between periodic complete versions~\cite{AeonG}.
\name applies this idea to the adjacency lists of HNSW. It leaves the latest lists in place and stores only the changed positions of an overwritten adjacency list as a reverse delta.

\textbf{Versioned graph indexes.}
ANNLib can snapshot a graph index after each batch of insertions and shares unchanged adjacency lists across snapshots~\cite{ANNLib}.
Its snapshots cover insertions only, and its evaluation reports their build time and memory usage on a Vamana graph~\cite{DiskANN} without querying earlier snapshots.
\name instead stores older lists as reverse deltas, versions vector replacements and deletions, and is evaluated on queries over every retained version.
TiGER records changing outgoing edge sets in its own versioned proximity graph to support time-range filtered nearest neighbor search~\cite{TiGER}.
TANNS supports timestamped nearest neighbor queries using a timestamp graph, and compressed TANNS using a historic neighbor tree~\cite{TANNS}.
Both TANNS variants keep every operation's state, while \name keeps at most one retained state per adjacency list per batch.

\section{Conclusion}
\label{sec:conclusion}

\name is a multi-version HNSW index that answers approximate nearest neighbor queries on any retained version of an evolving collection from one graph.
It stores each vector once, keeps the latest adjacency lists in place, and retains only what changed in earlier lists as reverse deltas.
Across four 1M datasets, \name uses on average 86.9\% less memory than naive versioning, 64.4\% less than TANNS and 36.4\% less than compressed TANNS.
These results show that historical search state can be retained inside one HNSW graph at a small fraction of the memory usage of naive versioning.

\bibliographystyle{ACM-Reference-Format}
\bibliography{ref}

\end{document}